\documentclass[letterpaper,journal]{IEEEtran}
\usepackage{amsmath,amssymb,amsfonts}
\usepackage{amsthm}
\usepackage{textcomp}
\usepackage{stfloats}
\usepackage{url}
\usepackage{graphicx}
\usepackage{cite}
\usepackage[hidelinks]{hyperref}

\newcommand{\SCthree}{SC\textsuperscript{3}}
\newtheoremstyle{propositioncolon}
  {\topsep}{\topsep}{\itshape}{}{\bfseries}{:}
  {5pt plus 1pt minus 1pt}{}
\theoremstyle{propositioncolon}
\newtheorem{lemma}{Lemma}
\newtheorem{proposition}{Proposition}

\theoremstyle{plain}

\begin{document}
\title{Content-Aware Command System Optimization for the Internet of Embodied AI Agents}
\author{Junzhao Hao,
        Wei Feng,~\IEEEmembership{Senior Member, IEEE,}
        Yunfei Chen,~\IEEEmembership{Fellow, IEEE,}
        Qingqing Wu,~\IEEEmembership{Senior Member, IEEE,}
        and Ning Ge,~\IEEEmembership{Member, IEEE}
    	\thanks{
    	J. Hao, W. Feng, and N. Ge are with the Department of Electronic Engineering, State Key Laboratory of Space Network and Communications, Tsinghua University, Beijing 100084,
    	China~(email: haojz23@mails.tsinghua.edu.cn, fengwei@tsinghua.edu.cn, gening@tsinghua.edu.cn). 
    	Y. Chen is with the Department of Engineering, University of Durham, Durham DH1 3LE, U.K. (email: yunfei.chen@durham.ac.uk).
    	Q. Wu is with the Department of Electronic Engineering, Shanghai Jiao Tong University, Shanghai 200240, China (email: qingqingwu@sjtu.edu.cn).
    }    
    }

\maketitle

\begin{abstract}
The limited capabilities of individual embodied artificial intelligence (AI) agents make multi-agent cooperation essential for complex missions.
When conventional terrestrial infrastructure is unavailable, an edge information hub (EIH) mounted on an autonomous aerial vehicle (AAV) can be deployed on site to command these agents.
Integrating sensing, computing, and communication capabilities, 
the EIH serves as the global \emph{eyes and brain}, 
coordinating heterogeneous agents that act as distributed \emph{hands and feet}.
In the resulting Internet of embodied AI agents (IoA), 
the EIH generates public commands intended for all agents 
and private commands intended for individual agents, 
thereby forming sensing--communication--computing--control (\SCthree{}) closed loops.
We model the EIH-to-agent command system using orthogonal public and private channels, 
with each private channel also delivering public commands not received over the public channel.
We then optimize the power allocation among these channels 
to minimize the sum of the linear quadratic regulator (LQR) costs across all \SCthree{} closed loops.
The original problem is reformulated as a tractable convex problem.
Under the assure-to-be-stable assumption, we derive expressions for the optimal transmit powers and reveal their dependence on the command content, channel parameters, and mission-target instability.
Simulation results show that the proposed design consistently outperforms baseline schemes.
These results highlight the importance of tailoring communication systems to both command content and control requirements in future IoAs.
\end{abstract}


\section{Introduction}
\IEEEPARstart{I}{n} remote or post-disaster areas, an increasing number of embodied artificial intelligence (AI) agents are envisioned to perform tasks so as to liberate human beings~\cite{liu2025embodied}.
In general, an individual agent may be unable to accomplish a complex mission because of its limited sensing, computing, and actuation capabilities~\cite{yu2026industry}.
Multiple agents must therefore cooperate~\cite{wu2025embodied}, 
which requires an effective command system.
However, conventional terrestrial infrastructure often provides insufficient coverage in remote areas and may become unavailable after disasters~\cite{mozaffari2019tutorial}.
To address this issue, an edge information hub (EIH) mounted on an autonomous aerial vehicle (AAV) can be deployed on site~\cite{lei2025eih}.
By integrating sensing, computing, and communication capabilities, the EIH serves as the global \emph{eyes and brain}, coordinating heterogeneous agents that act as distributed \emph{hands and feet}.
In such an Internet of embodied AI agents (IoA), the EIH senses the mission state, computes control commands, and transmits them to the agents for execution.
This process forms a sensing--communication--computing--control (\SCthree{}) closed loop, which constitutes the basic information-processing unit of an IoA.

In an IoA, the control commands transmitted to the agents comprise public commands intended for all agents and private commands intended for individual agents~\cite{li2026hmcf}.
For example, in wildfire suppression, public commands may direct all agents to protect a designated area, whereas a private command specifies where and how much fire suppressant a particular agent should apply.
This content structure motivates a content-aware EIH-to-agent command system that combines public and private channels.
The public channel delivers the public commands, while each private channel delivers private commands to its intended agent together with any public-command content not received over the public channel.
To avoid mutual interference, the public and private channels are assigned mutually orthogonal physical resources, such as orthogonal frequency bands~\cite{lee2016power}.
Given the limited transmit power of the EIH, jointly allocating power between these two types of channels is essential for improving the \SCthree{} closed-loop performance of the IoA.

Existing studies on \SCthree{} closed loops have investigated control-oriented resource allocation.
Lei et al. addressed power allocation in a network serving field robots~\cite{lei2023control}.
Fang et al. optimized communication and computing resource allocation within and across \SCthree{} closed loops~\cite{fang2025unmanned}.
Xu et al. studied joint communication and control optimization in wireless cloud robotic systems~\cite{xu2026control}.
However, these studies considered only private channels and thus did not account for their coordination with a public channel.
Conversely, public--private communication has been studied primarily from a communication-centric perspective.
Yang et al. addressed power allocation under quality-of-service constraints~\cite{yang2018power}, Vargas et al. explored sum-rate-oriented resource allocation~\cite{vargas2020twolayer}, and Abbas et al. investigated joint access-point selection and power allocation to maximize weighted sum spectral efficiency~\cite{abbas2025joint}.
Because these methods do not account for the interaction between communication and control, 
their direct application to closed-loop systems can substantially degrade control performance.

To bridge these gaps, we investigate content-aware optimization of a command system 
comprising both public and private channels from an \SCthree{} closed-loop perspective.
Accounting for heterogeneous channel conditions and mission targets, we formulate a joint power allocation problem that minimizes the sum of the linear quadratic regulator (LQR) costs across multiple \SCthree{} closed loops.
We first reformulate the original problem as a tractable convex problem by explicitly characterizing the optimal auxiliary variables.
Under the assure-to-be-stable assumption, we then derive expressions that clarify 
how the optimal power allocation depends on command content, channel parameters, and mission-target instability.
Finally, simulation results demonstrate 
that the proposed design outperforms both control-oriented and communication-oriented baselines, 
particularly as the IoA scales up.

\section{System Model}\label{sec:model}
\begin{figure}[t]
    \centering
    \includegraphics[width=\columnwidth]{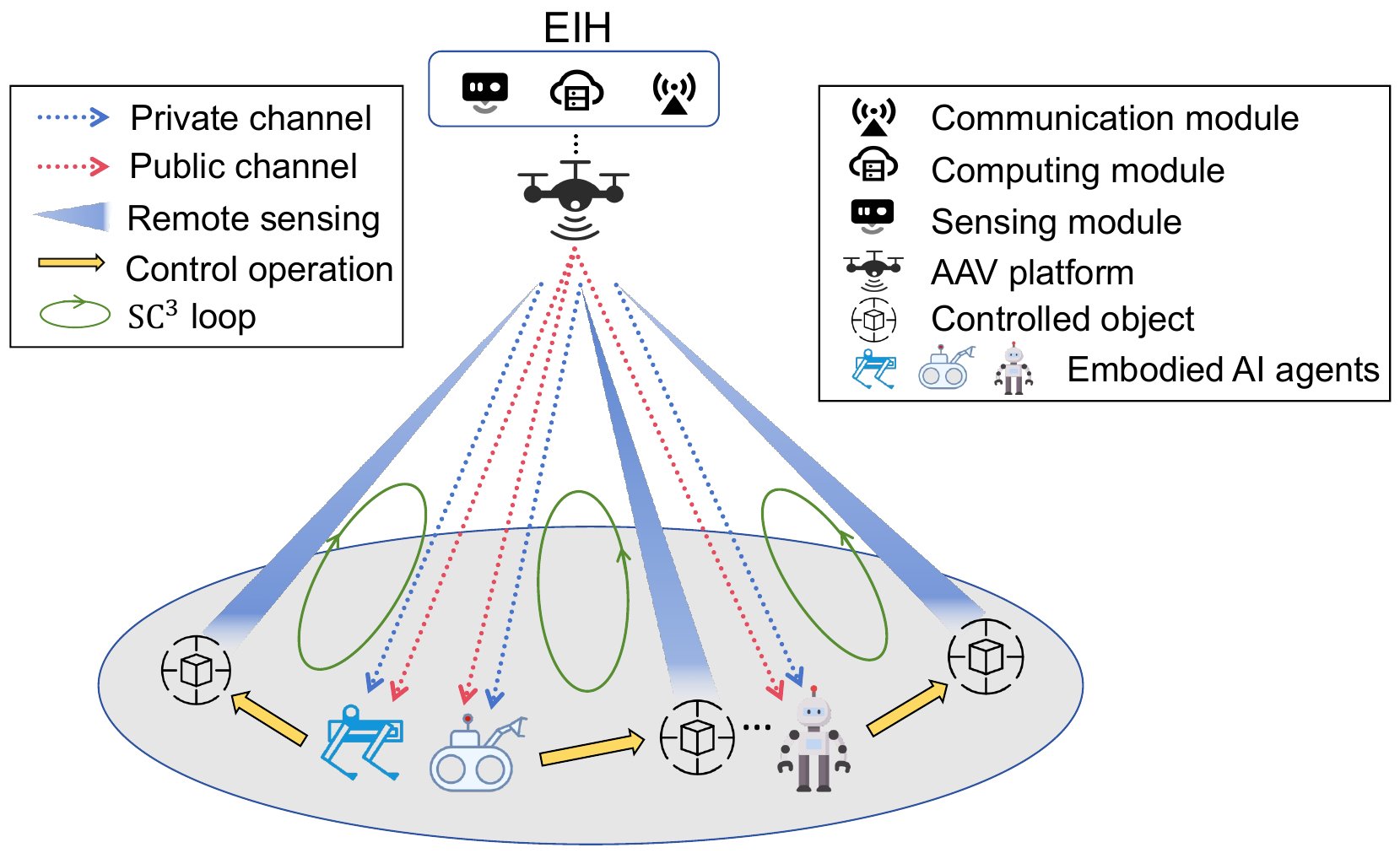}
    \caption{Illustration of a typical IoA system consisting of an AAV-mounted EIH and heterogeneous agents.
    The EIH serves as the global sensing and computing hub and transmits control commands over public and private channels
    to the agents, whose executions form $N$ \SCthree{} closed loops.
    }
    \label{fig:network_architecture}
\end{figure}

As illustrated in Fig.~\ref{fig:network_architecture}, we consider an IoA system comprising an AAV-mounted EIH and $N$ embodied AI agents.
The mission involves $N$ targets, with agent $k$ assigned to target $k$.
The EIH senses the mission state, computes control commands, and transmits them to the agents for execution, thereby forming $N$ parallel \SCthree{} closed loops.

The control commands comprise public commands intended for all agents and private commands intended for individual agents.
To exploit this public--private content structure, we model the EIH-to-agent command system using one public channel and $N$ private channels.
The EIH transmits public commands over the public channel.
Private channel $k$ delivers the private commands intended for agent $k$, together with any public-command content not received by that agent over the public channel.
The public channel and the $N$ private channels occupy mutually orthogonal frequency bands, each of bandwidth $B$.
Let $p_0$ denote the transmit power for the public channel and $p_k$ the transmit power for private channel $k$.
The total transmit power is constrained by
\begin{equation}
    p_0+\sum_{k=1}^{N}p_k\le P_{\max},
    \label{eq:power_constraint_model}
\end{equation}
where $P_{\max}$ is the transmit power budget of the EIH. 

The channel gain from the EIH to agent $k$ is modeled as
\begin{equation}
    h_k=g_k s_k.
\end{equation}
Here, $g_k$ represents large-scale fading and is given by
\begin{equation}
    g_k =
    \sqrt{\beta_0\left(\frac{\ell_0}{\ell_k}\right)^\eta}
    \,10^{-\frac{L_{\mathrm{LoS}}}{20}},
\end{equation}
where $\ell_k$ is the distance from the EIH to agent $k$, $\beta_0$ is the
reference channel gain at $\ell_0=1$~m, $\eta$ is the path-loss exponent, and
$L_{\mathrm{LoS}}$ is the line-of-sight loss.
Moreover, $s_k\sim\mathcal{CN}(0,1)$ represents fast-varying small-scale fading.
The ergodic capacity of the channel from the EIH to agent $k$ is given by
\begin{equation}
    C_k(p)
    =\mathbb E_{s_k}\!\left[
    \log_2\!\left(1+\frac{p g_k^2|s_k|^2}{\sigma^2}\right)
    \right],
    \label{eq:ergodic_closed_form}
\end{equation}
where $\sigma^2$ is the additive white Gaussian noise power over $B$.
According to~\cite{feng2013virtualmimo},
\eqref{eq:ergodic_closed_form} has a closed-form approximation
\begin{equation}
\widetilde{C}_k(p,u)=
\log_2\!\left(u+\frac{pg_k^2}{\sigma^2}\right)
-\left(1-\frac{1}{u}\right)\log_2 \mathrm{e},
\label{eq:ergodic_capacity}
\end{equation}
where $u\ge1$ is an auxiliary variable.
For fixed $p$, minimizing $\widetilde{C}_k(p,u)$ over $u$ yields the capacity approximation
$\widetilde{C}_k(p)\triangleq\min_{u\ge1}\widetilde{C}_k(p,u)$.

Let $D$ denote the number of public-command bits generated in each period and $T$ denote the transmission duration within that period.
The transmission rate on the public channel is given by
\begin{equation}
    r_{\mathrm{c}}(p_0)=\min\!\left\{\frac{D}{T},\,\max_{1\le j\le N}B\widetilde{C}_j(p_0)\right\}.
    \label{eq:common_transmission_rate}
\end{equation}
Accordingly, the public-channel rate available to loop $k$ is upper bounded by $\min\{r_{\mathrm{c}}(p_0),B\widetilde{C}_k(p_0)\}$.
In a Gaussian broadcast channel, the strongest receiver can decode at its channel capacity, 
while each weaker receiver can obtain information at its own capacity~\cite[Corollary~3]{bustin2016snr}.
Hence, the public-channel rate available to loop $k$ is modeled as
$\min\{r_{\mathrm{c}}(p_0),B\widetilde{C}_k(p_0)\}=\min\{\frac{D}{T},B\widetilde{C}_k(p_0)\}$.
We assume that the private and remaining public commands are sufficient to fully utilize the capacity of the private channel.
The total achievable rate in loop $k$ is therefore modeled as
\begin{equation}
    r_k(p_0,p_k)= B \widetilde{C}_k(p_k)+\min\{\frac{D}{T},\,B\widetilde{C}_k(p_0)\}.
    \label{eq:effective_information}
\end{equation}

For the sensing and control components of each \SCthree{} closed loop, we adopt a discrete-time linear time-invariant model.
The state and observation equations for loop $k$ are
\begin{align}
    \boldsymbol{X}_{k,i+1} &= \boldsymbol{A}_k \boldsymbol{X}_{k,i}+\boldsymbol{B}_k \boldsymbol{U}_{k,i}+\boldsymbol{V}_{k,i},\label{eq:state_model}\\
    \boldsymbol{Y}_{k,i} &= \boldsymbol{H}_k \boldsymbol{X}_{k,i}+\boldsymbol{W}_{k,i}.\label{eq:obs_model}
\end{align}
Here, $i$ is the time index.
$\boldsymbol{X}_{k,i}\in\mathbb{R}^{n}$ is the state of target $k$,
$\boldsymbol{U}_{k,i}\in\mathbb{R}^{m}$ is the control input,
and $\boldsymbol{Y}_{k,i}\in\mathbb{R}^{q}$ is the EIH's observation.
$\boldsymbol{A}_k\in\mathbb{R}^{n\times n}$,
$\boldsymbol{B}_k\in\mathbb{R}^{n\times m}$, and
$\boldsymbol{H}_k\in\mathbb{R}^{q\times n}$
are the state, input, and observation matrices, respectively.
$\boldsymbol{V}_{k,i}\in\mathbb{R}^{n}$ and $\boldsymbol{W}_{k,i}\in\mathbb{R}^{q}$
denote the zero-mean Gaussian white process and observation noise, respectively.
We measure closed-loop performance using the LQR cost
\begin{equation}
    \mathrm{LQR}_k\triangleq
    \lim_{t\to\infty}\mathbb{E}\!\left[
    \frac{1}{t}\sum_{i=0}^{t-1}
    \left(\boldsymbol{X}_{k,i}^{\top}\boldsymbol{\mathcal{Q}}_k\boldsymbol{X}_{k,i}
    +\boldsymbol{U}_{k,i}^{\top}\boldsymbol{\mathcal{R}}_k\boldsymbol{U}_{k,i}\right)\right].
    \label{eq:lqr_cost_ieee}
\end{equation}
Here, $\boldsymbol{\mathcal{Q}}_k\succeq0$ and $\boldsymbol{\mathcal{R}}_k\succeq0$ are given weighting matrices.
When $r_k T>\log_2\lvert\det\boldsymbol{A}_k\rvert$, the LQR cost admits the following lower bound as a function of the achievable rate $r_k$~\cite{kostina2019rate}
\begin{equation}
    l_k(r_k) = b_k +
    \frac{n\lvert\det(\boldsymbol{N}_k \boldsymbol{M}_k)\rvert^{\frac{1}{n}}}
    {2^{\frac{2}{n}\left(r_k T-\log_2\lvert\det \boldsymbol{A}_k\rvert\right)}-1}.
    \label{eq:lk_piecewise_ieee}
\end{equation}
Here, $b_k$ is the LQR cost without communication distortion, 
and $\boldsymbol{M}_k$ and $\boldsymbol{N}_k$ are obtained from the algebraic Riccati equations in~\cite{kostina2019rate}.
We use this lower bound as a tractable metric for the closed-loop performance of loop $k$.

\section{Content-Aware Command System Design}\label{sec:solution}
The joint power allocation problem for balancing the public and private channels is formulated as
\begin{subequations}\label{eq:P1_aux}
\begin{align}
\mathrm{P1}:\;
&\min_{\boldsymbol{p}}\max_{\boldsymbol{u}}\quad
\sum_{k=1}^{N}l_k\bigl(r_k(\boldsymbol{p},\boldsymbol{u})\bigr),
\label{eq:P1_aux_obj}\\
\mathrm{s.t.}\quad
&r_k(\boldsymbol{p},\boldsymbol{u})
=B\widetilde{C}_k(p_k,u_k)+\min\!\left\{\frac{D}{T},B\widetilde{C}_k(p_0,u_{0k})\right\},
\notag\\
&\hspace{0.5\columnwidth}k=1,\ldots,N,
\label{eq:P1_rate_ieee}\\
&r_k(\boldsymbol{p},\boldsymbol{u})T>\log_2|\det \boldsymbol{A}_k|,
\quad k=1,\ldots,N,\ \forall\,\boldsymbol{u}\ge\mathbf{1},
\label{eq:P1_aux_stability}\\
&p_0+\sum_{k=1}^{N}p_k\le P_{\max},
\label{eq:P1_aux_power}\\
&p_0\ge0,\quad p_k\ge0,\quad k=1,\ldots,N,
\label{eq:P1_nonnegative}\\
&u_{0k}\ge1,\quad u_k\ge1,\quad k=1,\ldots,N,
\label{eq:P1_aux_integer}
\end{align}
where $\boldsymbol{p}=[p_0,p_1,\ldots,p_N]^\top$ denotes the power allocation vector, 
and $\boldsymbol{u}=[u_{01},\ldots,u_{0N},u_1,\ldots,u_N]^\top$ denotes the auxiliary vector. 
Constraint~\eqref{eq:P1_aux_stability} ensures stability at the minimum rate over all admissible auxiliary variables $\boldsymbol{u}$.
\end{subequations}
The inner maximization is generally nonconcave in $\boldsymbol{u}$, making P1 difficult to solve directly.
We therefore establish the following lemma to obtain a tractable convex reformulation.

\begin{lemma}\label{prop:convex_reformulation}
For a fixed feasible $\boldsymbol{p}$, an optimal $\boldsymbol{u}^*(\boldsymbol{p})$ for P1 is given by
\begin{equation}
u^*_{0k}(p_0)=\frac{1+\sqrt{1+\frac{4p_0 g_k^2}{\sigma^2}}}{2},\quad 
u^*_{k}(p_k)=\frac{1+\sqrt{1+\frac{4p_k g_k^2}{\sigma^2}}}{2}.
\label{eq:auxiliary_optimum}
\end{equation}
Let $r_k(\boldsymbol{p})=r_k(\boldsymbol{p},\boldsymbol{u}^*(\boldsymbol{p}))$. 
Then the resulting objective $\sum_{k=1}^{N}l_k\bigl(r_k(\boldsymbol{p})\bigr)$ is convex in $\boldsymbol{p}$.
\end{lemma}

\begin{proof}
For fixed $\boldsymbol{p}$, minimizing $\widetilde{C}_k(p_0,u_{0k})$
and $\widetilde{C}_k(p_k,u_k)$ over $u_{0k},u_k\ge1$ yields
$u^*_{0k}(p_0)$ and $u^*_{k}(p_k)$ in~\eqref{eq:auxiliary_optimum}.
Because $l_k$ decreases with the achievable rate, these choices minimize $r_k$ and hence maximize $l_k$.
For fixed $u\ge1$, $\widetilde{C}_k(p,u)$ is concave in $p$.
Its pointwise minimum $\widetilde{C}_k(p)=\min_{u\ge1}\widetilde{C}_k(p,u)$ is therefore also concave in $p$, which implies that $r_k(\boldsymbol{p})$ is concave in $\boldsymbol{p}$.
Moreover, $l_k$ is convex and decreasing in $r_k$ under constraint~\eqref{eq:P1_aux_stability}.
Consequently, the composition $l_k\bigl(r_k(\boldsymbol{p})\bigr)$ is convex in $\boldsymbol{p}$.
\end{proof}
By Lemma~\ref{prop:convex_reformulation}, P1 is equivalent to the following problem.
\begin{subequations}\label{eq:P2}
\begin{align}
\mathrm{P2}:\;
&\min_{\boldsymbol{p}}\quad
\sum_{k=1}^{N}l_k\bigl(r_k(\boldsymbol{p})\bigr),
\label{eq:P2_obj}\\
\mathrm{s.t.}\quad
&r_k(\boldsymbol{p})
=B\widetilde{C}_k(p_k)+\min\!\left\{\frac{D}{T},B\widetilde{C}_k(p_0)\right\},
\notag\\
&\hspace{0.5\columnwidth}k=1,\ldots,N,
\label{eq:P2_rate}\\
&r_k(\boldsymbol{p})T>\log_2\lvert\det \boldsymbol{A}_k\rvert,
\quad k=1,\ldots,N,
\label{eq:P2_stability}\\
&\eqref{eq:P1_aux_power},\quad
\eqref{eq:P1_nonnegative},\notag
\end{align}
\end{subequations}
Since $r_k(\boldsymbol{p})=\min_{\boldsymbol{u}\ge\mathbf1}r_k(\boldsymbol{p},\boldsymbol{u})$,
constraint~\eqref{eq:P1_aux_stability} for all $\boldsymbol{u}\ge\mathbf1$
is equivalent to~\eqref{eq:P2_stability}.
The objective is convex by Lemma~\ref{prop:convex_reformulation}.
Moreover, the superlevel set of the concave function $r_k(\boldsymbol{p})$ defined by constraint~\eqref{eq:P2_stability} is convex, as are the affine power constraints.
Thus, P2 is a convex problem.

To obtain further analytical insight, we next characterize 
the optimal private-channel powers for a fixed public-channel power $p_0$.
We adopt the assure-to-be-stable assumption, under which the achievable rate is sufficiently above the stability threshold in~\eqref{eq:P2_stability}, such that
\begin{equation}
    2^{\frac{2}{n}[r_k(\boldsymbol{p})T-\log_2|\det \boldsymbol{A}_k|]}\gg1.
    \label{eq:assure_stable_assumption}
\end{equation}

\begin{proposition}\label{prop:private_power}
For fixed $0\le p_0<P_{\max}$, under the assure-to-be-stable assumption~\eqref{eq:assure_stable_assumption},
the optimal private-channel power $p_k^*$ is given by
\begin{align}
    &p_k^*(\lambda)=\frac{\sigma^2}{4g_k^2}
    \Bigl(\Bigl[1+\frac{2BT}{n+2BT}
    \bigl[W_0\!\bigl(-\frac{BT}{n+2BT}\times{}
    \notag\\
    &\Bigl(
    \tfrac{\lambda\sigma^2
    2^{\frac{2\min\{D,BT\widetilde{C}_k(p_0)\}}{n}}}
    {2BTg_k^2|\det(\boldsymbol{N}_k\boldsymbol{M}_k\boldsymbol{A}_k^2)|^{\frac1n}
    \mathrm{e}^{\frac{2BT}{n}}}
    \Bigr)^{\frac{n}{2(n+2BT)}}
    \bigr)\bigr]^{-1}\Bigr]^2-1\Bigr),
    \label{eq:private_power_lambert}
\end{align}
when
\begin{equation}
\lambda<
\frac{2BTg_k^2|\det(\boldsymbol{N}_k\boldsymbol{M}_k\boldsymbol{A}_k^2)|^{\frac1n}}{\sigma^2}
2^{-\frac{2\min\{D,BT\widetilde{C}_k(p_0)\}}n}.
\label{eq:private_power_cutoff}
\end{equation}
Otherwise, $p_k^*(\lambda)=0$.
Here $W_0$ denotes the principal real branch of the Lambert
$W$ function, and $\lambda>0$ is determined uniquely by
$\sum_{k=1}^{N}p_k^*(\lambda)=P_{\max}-p_0.$
\end{proposition}

\begin{proof}
For fixed $p_0$, the optimization problem over $\{p_k\}$ remains convex and can be solved using Lagrangian duality and the Karush--Kuhn--Tucker (KKT) conditions.
Since the objective $l_k\bigl(r_k(\boldsymbol{p})\bigr)$ strictly decreases in $p_k$, 
the power budget constraint~\eqref{eq:P1_aux_power} is active at the optimum.
Under~\eqref{eq:assure_stable_assumption},  we neglect the $-1$ in the
denominator of~\eqref{eq:lk_piecewise_ieee}.
The KKT conditions yield~\eqref{eq:private_power_lambert} when~\eqref{eq:private_power_cutoff} holds; otherwise, they yield $p_k^*=0$.
Because $p_k^*(\lambda)$ strictly decreases with $\lambda$ when $p_k^*(\lambda)>0$, 
the power-budget equality uniquely determines $\lambda$.
\end{proof}

By Proposition~\ref{prop:private_power}, the factor $|\det(\boldsymbol{N}_k\boldsymbol{M}_k\boldsymbol{A}_k^2)|^{\frac{1}{2(n+2BT)}}$ in~\eqref{eq:private_power_lambert} captures the influence of mission-target instability 
on optimal private-channel power allocation.
Consider two otherwise identical loops with $\boldsymbol{A}_i=\alpha\boldsymbol{A}_j$, where $\alpha>1$.
The algebraic Riccati equations give $|\det(\boldsymbol{N}_i\boldsymbol{M}_i)|\ge|\det(\boldsymbol{N}_j\boldsymbol{M}_j)|$.
Thus, the larger $\log_2|\det\boldsymbol{A}_i|$ increases the factor $|\det(\boldsymbol{N}_i\boldsymbol{M}_i\boldsymbol{A}_i^2)|^{\frac{1}{2(n+2BT)}}$ and, at a fixed dual variable $\lambda$, leads to a larger $p_i^*$.
In this sense, the private-channel power allocation prioritizes the more unstable loop.

\begin{proposition}\label{prop:common_power}
When $p_0^*>0$, $BT\widetilde{C}_j(p_0^*)\ne D$, and $p_j^*>0$ for every $j$, the optimal public-channel power $p_0^*$ satisfies
\begin{equation}
\sum_{k:\,BT\widetilde{C}_k(p_0^*)<D}
\left[
\frac{u^*_{k}(p_k^*)}
{u^*_{0k}(p_0^*)}
\right]^2=1,
\label{eq:common_power_allocation}
\end{equation}
where $p_k^*$ is the corresponding optimal private-channel power in P2,
and the auxiliary variables are given by~\eqref{eq:auxiliary_optimum}.
\end{proposition}

\begin{proof}
For fixed $p_0$, partial minimization over $\{p_k\}$ preserves convexity. 
Therefore, the resulting problem in $p_0$ is convex.
At an interior optimum with respect to $p_0$, Lagrangian duality and the KKT conditions give
\begin{equation}
\sum_{k:\,BT\widetilde{C}_k(p_0^*)<D}
B\widetilde{C}_k'(p_0^*)l_k'\bigl(r_k(\boldsymbol{p}^*)\bigr)=-\lambda.
\label{eq:common_power_kkt}
\end{equation}
Substituting the KKT condition
$B\widetilde{C}_k'(p_k^*)l_k'(r_k(\boldsymbol{p}^*))=-\lambda$
into~\eqref{eq:common_power_kkt} and evaluating the derivatives of
$\widetilde{C}_k$ yield~\eqref{eq:common_power_allocation}.
\end{proof}

The command content couples public- and private-channel power allocation
through the term $\min\{D,BT\widetilde{C}_k(p_0)\}$. When some loops
satisfy $BT\widetilde{C}_k(p_0^*)>D$ and others satisfy
$BT\widetilde{C}_k(p_0^*)<D$, a small increase in $D$ at fixed
$p_0=p_0^*$ decreases $\lambda$ and increases $p_k^*$ for the loops
with $BT\widetilde{C}_k(p_0^*)<D$. Provided no loop switches between
the two groups, the left-hand side
of~\eqref{eq:common_power_allocation} then exceeds one at the previous
$p_0^*$, so the optimal public-channel power $p_0^*$ increases.
Once $D>BT\widetilde{C}_j(p_0^*)$ for every $j$, the term
$\min\{D,BT\widetilde{C}_j(p_0^*)\}$ equals
$BT\widetilde{C}_j(p_0^*)$ for every loop.
The optimal power allocation is then independent of further increases in $D$.

The impact of channel parameters on the optimal power allocation can be nonmonotonic.
Under the assure-to-be-stable assumption, suppose that $p_0^*>0$,
$BT\widetilde{C}_j(p_0^*)\ne D$, and $p_j^*>0$ for every $j$.
For a loop satisfying $BT\widetilde{C}_k(p_0^*)>D$,
Propositions~\ref{prop:private_power} and~\ref{prop:common_power} give
\begin{align}
    &\operatorname{sgn}\!\left(
    \frac{\partial p_k^*}{\partial g_k^2}\right)
    =-\operatorname{sgn}\!\left(
    \frac{\partial p_0^*}{\partial g_k^2}\right)
    \notag\\
    &\quad=\operatorname{sgn}\!\left(
    \frac{1}{2u^*_{k}(p_k^*)-1}
    -\frac{2BT[u^*_{k}(p_k^*)-1]}{nu^*_{k}(p_k^*)}
    \right).
    \label{eq:channel_gain}
\end{align}
The sign in~\eqref{eq:channel_gain} changes from positive to negative as $u^*_{k}(p_k^*)$ increases through
$
\bar u=
\frac{n+6BT+\sqrt{n^2+12nBT+4B^2T^2}}{8BT}.
$
When $u^*_{k}(p_k^*)<\bar u$, 
a larger $g_k$ increases the private-channel power $p_k^*$
and decreases the public-channel power $p_0^*$. 
When $u^*_{k}(p_k^*)>\bar u$, the optimal power allocation changes in the opposite direction.

\section{Simulation Results and Discussion}\label{sec:sim}
Unless otherwise specified, we consider $N=20$ embodied AI agents.
Each channel has bandwidth $B=3$~kHz, and the Gaussian noise power is $\sigma^2=10^{-14}$~W.
For the EIH--agent channels, we set $\beta_0=10^{-6}$, $L_{\mathrm{LoS}}=1$~dB, and $\eta=2.6$.
For sensing and control parameters, we set $T=0.01$~s, $n=200$, $\boldsymbol{A}_k=2^{\frac{\log_2|\det \boldsymbol{A}_k|}{n}}\boldsymbol{I}_n$,
$\boldsymbol{\mathcal{Q}}_k=\boldsymbol{\mathcal{R}}_k=0.01\boldsymbol{I}_n$ and $\boldsymbol{B}_k=\boldsymbol{H}_k=\boldsymbol{I}_n$.
The process and observation noise covariance matrices are set to
$\boldsymbol{\Sigma}_{V,k}=\boldsymbol{\Sigma}_{W,k}=0.5\boldsymbol{I}_n$.

\begin{figure}[t]
    \centering
    \includegraphics[width=\columnwidth]{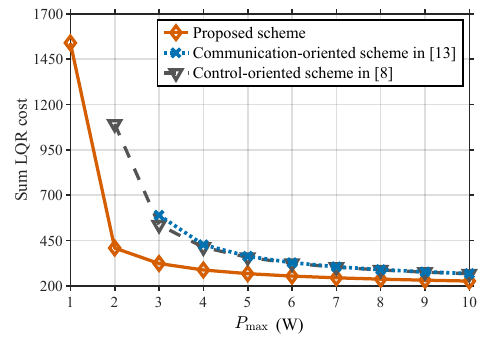}
    \caption{Sum LQR cost achieved by different schemes versus the transmit power budget $P_{\max}$.}
    \label{fig:power_cost}
\end{figure}

Fig.~\ref{fig:power_cost} compares the sum LQR cost achieved by the proposed scheme, the control-oriented scheme in~\cite{lei2023control}, and the communication-oriented scheme in~\cite{abbas2025joint}.
The control-oriented scheme sets $p_0=0$, divides the total bandwidth $(N+1)B$ among $N$ private channels, and optimizes the transmit powers to minimize the sum LQR cost.
The communication-oriented scheme jointly allocates power to the public and private channels to maximize the sum of the achievable rates across the $N$ closed loops.
We vary $P_{\max}$ from $1$ to $10$~W and set $D=40$~bits/period.
The proposed scheme achieves the lowest sum LQR cost for every considered power budget.
The control-oriented scheme incurs a higher cost and fails to stabilize the system at $P_{\max}=1$~W, yielding an infinite cost, 
because it neither accounts for shared public commands nor exploits the public channel.
The communication-oriented scheme achieves the highest sum LQR cost and yields an infinite cost when $P_{\max}\le2$~W.
This result confirms that power allocation based solely on communication metrics can severely degrade closed-loop performance when control requirements are ignored.

\begin{figure}[t]
    \centering
    \includegraphics[width=\columnwidth]{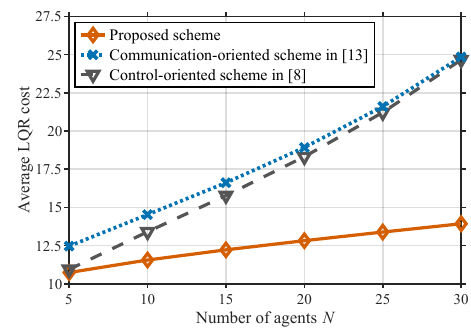}
    \caption{Average LQR cost achieved by different schemes versus the number of embodied AI agents $N$.}
    \label{fig:population_cost}
\end{figure}

Fig.~\ref{fig:population_cost} compares the average LQR cost of the proposed scheme and the two baselines as the number of agents $N$ increases.
We set $N=5,10,\ldots,30$, $P_{\max}=30$~W, and $D=65$~bits/period.
The IoA is expanded by replicating five loops.
For small $N$, the proposed scheme achieves an average LQR cost close to that of the control-oriented scheme.
As $N$ increases, the performance gap widens, demonstrating the benefit of using the public channel to distribute shared commands.
The average LQR cost of all schemes increases with $N$ because the fixed power budget must support more closed loops.
Nevertheless, the proposed scheme consistently achieves the lowest cost and the slowest cost growth.

\begin{figure}[t]
    \centering
    \includegraphics[width=0.9\columnwidth]{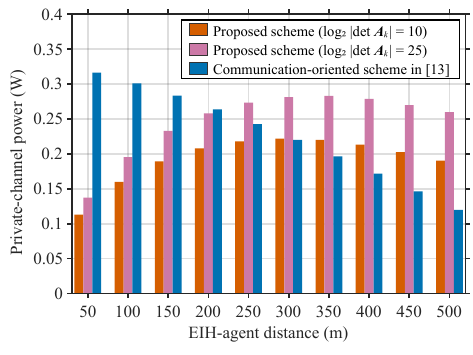}
    \caption{Private-channel powers under different schemes.}
    \label{fig:private_allocation}
\end{figure}

Fig.~\ref{fig:private_allocation} compares the private-channel powers under the proposed and communication-oriented schemes at $P_{\max}=5$~W and $D=60$~bits/period.
Ten distances are evenly spaced within $[50,500]$~m, with two loops at each distance having $\log_2|\det\boldsymbol{A}_k|=10$ and $25$~bits/period, respectively.
Because the communication-oriented scheme considers only channel conditions, it allocates equal power to the two loops at each distance and more power to loops with better channels.
By contrast, the proposed scheme allocates more power to the loop with $\log_2|\det\boldsymbol{A}_k|=25$~bits/period at each distance, accounting for its greater instability.
Moreover, as the distance increases, the private-channel powers under the proposed scheme first increase and then decrease,
which is consistent with the nonmonotonic dependence on channel parameters 
characterized by~\eqref{eq:channel_gain}.

\begin{figure}[t]
    \centering
    \includegraphics[width=0.9\columnwidth]{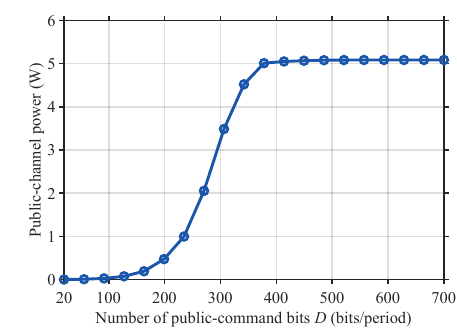}
    \caption{Public-channel power versus the number of public-command bits $D$.}
    \label{fig:public_allocation}
\end{figure}

Fig.~\ref{fig:public_allocation} shows the optimal public-channel power versus the number of public-command bits $D$.
We set $P_{\max}=10$~W and vary $D$ from $20$ to $700$~bits/period.
The results exhibit a turning point beyond which $\frac{D}{T}>B\widetilde{C}_k(p_0^*)$ for every loop.
Before this point, $p_0^*$ increases with $D$.
Beyond it, $p_0^*$ remains constant because the optimality conditions no longer depend explicitly on $D$.
This saturation behavior is consistent with the analytical characterization in Section~\ref{sec:solution}.

\section{Conclusion}\label{sec:conclusion}
In this paper, we investigated a content-aware command system for an IoA that combines public and private channels.
To improve \SCthree{} closed-loop performance, we formulated a joint power allocation problem that minimizes the sum LQR cost 
and reformulated it as a tractable convex problem.
Under the assure-to-be-stable assumption, 
we derived characterizations of the optimal power allocation with respect to command content, channel parameters, and mission-target instability.
Simulation results showed that the proposed design effectively balances public and private channels and significantly outperforms baseline schemes, 
highlighting the importance of jointly accounting for command content and control requirements in the design of communication systems for future IoAs.

\end{document}